\documentclass[10pt,conference]{IEEEtran}
\usepackage{graphicx}
\usepackage{booktabs}
\usepackage{tabularx}
\usepackage{array}
\usepackage{amsmath}
\usepackage{url}
\usepackage[hidelinks]{hyperref}
\newcolumntype{Y}{>{\raggedright\arraybackslash}X}
\graphicspath{{figures/}}
\title{The Second Life of a Human Decision: Nudging and Automation in Dependency Maintenance}
\author{\IEEEauthorblockN{Matthew Jin}\IEEEauthorblockA{Microsoft, USA}
\and\IEEEauthorblockN{Gabriel Castro}\IEEEauthorblockA{Microsoft, USA}}
\begin{document}
\maketitle
\begin{abstract}
In Microsoft's Dependabot deployment, a human decision on a pull request (PR) resolves that PR and supplies a supervised label for later automation. We examine how Nudger, the notification system, affects this feedback loop. A Teams nudge raises the first-human-action hazard 45-fold in its delivery hour (95\% CI [39.90, 50.82]; 60,507-PR source frame). Survival-weighted g-computation estimates 8,017 additional production labels [5,566, 10,479] over the observed follow-up of 30,718 nudged PRs. Refitting acceleration and suppression without those labels yields modest ranking changes but larger policy changes. Each world chooses its own 80\%-precision validation threshold; test identities, labels and observed outcomes stay fixed, with repository-history features reconstructed from each world's own record. Acceleration, which adds bot approvals to PRs expected to merge, selects 19.21 percentage points fewer test PRs; 86.8\% of dropped selections merged. Suppression, which closes PRs expected not to merge, selects 4.32 percentage points more, adding about 1,018 PRs the factual policy left alone; 38.8\% of these merged, and the selected set's observed merge rate rises from 16.71 to 20.96 per 100. A shadow-period projection estimates 64.7 observable activity units avoided and 14.4 merges forgone per 100 suppressed PRs, or 4.50 units per merge forgone. Auto Merge adoption is associated with 16.3\% [12.1\%, 20.7\%] more model-standardized expected merges among acceleration-marked PRs in adopting repositories. Notification thus affects which PRs receive human attention, the training evidence that follows, and downstream automation decisions.

\end{abstract}
\section{Introduction}
Dependency-update bots reduce the work needed to propose fixes, but the resulting pull requests (PRs) still require human decisions. Dependabot opens security, version and container-image update PRs across Microsoft's Azure DevOps repositories. In one open-source study, about a third of Dependabot security PRs were not merged \cite{alfadel2021dependabot}. The practical problem is processing these fixes without letting the demand for human attention grow in proportion to PR volume. We analyze 60,507 PRs opened in 9,489 repositories between May and December 2025 (Table~\ref{tab:populations}).

Our deployment uses four handlers to obtain human decisions or automate PR handling (Section II). Nudger prompts a person or group to review a waiting PR. Acceleration provides a secondary bot approval after human approval; suppression uses a separate model to close PRs expected not to merge. Auto Merge offers an opt-in completion path for accelerated PRs where repository policy permits.

A Dependabot PR that receives no human decision is closed by an age policy after 30 days and contributes no supervised outcome to the training data used by acceleration and suppression. Their training labels come from earlier PRs that were merged, abandoned or fixed by hand; PRs that expire without a decision provide none.

At Dependabot scale, these handlers address different parts of the same operational problem: deciding where human attention is required and where PRs can proceed through automated handling. Nudger seeks human decisions on PRs that would otherwise remain unresolved; acceleration and suppression use prior human outcomes to automate approval and closure decisions; Auto Merge can complete some accelerated PRs without another human approval. Because the learned handlers use human outcomes as supervised labels, the process that obtains those outcomes also affects the evidence available to later automation. This creates a feedback loop in which developer notification can change not only the PRs that receive human attention, but also the behavior of the automation applied to later PRs (Fig. 1).

\begin{figure}[t]
\centering
\includegraphics[width=\columnwidth]{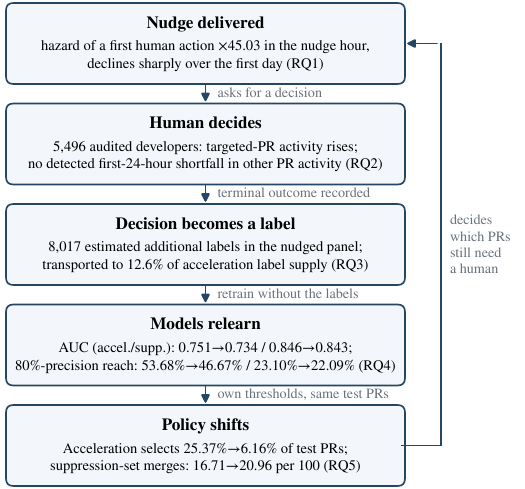}
\caption{The feedback loop this paper measures, read top to bottom, with the headline result for each link. Each link is estimated with its own design and population.}
\label{fig:loop}
\end{figure}
We study how notification affects human responses, other observable PR activity, and the supply of training labels. We then follow those labels into the learned models and their policies. Teams nudges are associated with a 45-fold increase in first-human-action hazard in the delivery hour. We detect no first-day shortfall in other recorded PR activity, and estimate additional production labels over the nudged PRs' observed follow-up.

We then examine whether removing the estimated Nudger-attributable labels changes downstream automation. Retrained models change little in overall ranking quality, but their separately selected operating points produce larger policy changes on the same factual test PRs. Acceleration selects fewer PRs, while suppression selects more, including more PRs observed to merge.

We evaluate each link using the design and population appropriate to its production process (Section III). Operationally, suppression trades PR throughput for reduced observable human activity, while acceleration adds merges without added recorded human work at its cutoff. We also assess Auto Merge adoption downstream of acceleration and its association with more model-standardized expected merges.

Our contribution has two parts. To our knowledge, this is the first publicly documented production deployment in which dependency-update PRs are accelerated and suppressed by learned propensity models trained on an organization's own human decisions, alongside developer notification and automated completion; Section XI places the system among the established techniques it combines. More importantly, we provide an empirical account of the resulting feedback loop from notification to human decision, training label, retrained model, and downstream policy. The results show that these components cannot be evaluated entirely in isolation: changing how the system obtains human decisions can change the training evidence available to later automation and therefore the automation policy itself. For practitioners, the implication is that notification, human review, model training, and automated handling are parts of one operational pipeline, even when they are implemented as separate services.

\section{Production system and research questions}
\subsection{Four handlers}
Dependabot opens security, version and container-image update PRs across Microsoft's Azure DevOps repositories. Four production handlers govern how those PRs are reviewed and progressed. Nudger sends a Teams message, email digest or escalation about a waiting PR to a person or group tied to it and asks for a human decision.

Acceleration scores every PR at creation with an ensemble over 79 features and acts above a per-type threshold set for 80\% precision on validation data. Human approval is still required: after it, acceleration adds a Fast-Track marker, a secondary bot approval, and a build requeue. Suppression uses a separate model trained to predict non-merge, with its own thresholds, and closes PRs whose score exceeds the threshold. Both learn from the same kind of evidence: the terminal outcomes of earlier PRs in the same repository, package and window. Auto Merge is an opt-in path for PRs that acceleration has already marked. Where repository policy permits, its sign-off can satisfy the required reviewer configuration without an additional human approval. We date repository adoption from a repository's first qualifying Auto Merge completion.

Nudger has three channels. Direct Teams messages go to individual developers, Monday through Wednesday, after a reviewer recommender has tagged them on the PR. A weekly email digest leaves at a single wall-clock instant on Wednesdays. Escalations fire on security PRs after a week of ignored nudges. On an accelerated PR the Teams message is a card with an embedded approve button and a link to the diff; on a plain-review PR it is text that sends the developer back to Azure DevOps.

\subsection{How a decision becomes a label}
The models learn from terminal human outcomes: Merged, HumanAbandoned and ManualFix. PRs closed by the 30-day age policy or still open at the end of observation are censored, not labeled. Nudger therefore affects both the number and composition of labels available for training.

\subsection{Research questions}
RQ1 (Action). Does a nudge cause a human to act on the PR, and how quickly?

RQ2 (Displacement). Does the additional Dependabot activity appear as a shortfall in the developer's other observable PR activity?

RQ3 (Labels). How many human decisions attributable to Nudger become production training labels, and of what kind?

RQ4 (Learning). What changes in the learned models and selected operating points when Nudger-attributable labels are removed from training and validation?

RQ5 (Policy). Given those retrained models and independently selected operating points, which automation decisions change on the same fixed factual test PRs?

RQ6 (Operational impact). How do acceleration and suppression change the tradeoff between observable human activity and PR outcomes?

\section{Data and Research Design}
The six questions draw on five data sets (Table~\ref{tab:populations}), with RQ4 and RQ5 reading the same retraining experiment at two levels. The unit of observation differs across questions (a PR-hour at risk, a developer-day of activity, a supervised label, or a scored test PR), and no denominator is shared across sections. We state each design and its identifying interpretation here; the results sections report what the evidence shows.

This study is a secondary analysis of operational telemetry collected in the ordinary course of running Dependabot at Microsoft; no data were collected for research purposes and no developers were contacted. Results are reported in aggregate only.

\noindent\textbf{AI assistance.} Generative AI was not used to implement the system under study or to design or collect its operational data. Microsoft 365 Copilot assisted with analysis of the resulting data, including analysis code and result checks. The authors verified the model outputs for consistency and correctness.

\subsection{RQ1: Nudges and PR Engagement}
The panel holds 14,255,708 PR-hours from creation to exit, capped at 30 days and censored on December 7, 2025, the day acceleration began acting. The primary sample is the 30,718 PRs that were eventually nudged, with 14,830 first-engagement events. A PR contributes not-yet-nudged exposure until its first delivery, after which each subsequent delivery updates its treatment history. Thus treatment varies over time: a PR is not simply classified as "nudged" for its entire lifetime, and the comparison is never between "ever nudged" and "never nudged".

\begin{table}[t]
\caption{One data set per question. Counts belong to their own analysis; there is no pooled end-to-end cohort.}
\label{tab:populations}
\centering
\small
\begin{tabularx}{\columnwidth}{@{}YYY@{}}
\toprule
\textbf{Question} & \textbf{Population} & \textbf{Scope} \\
\midrule
RQ1 hazard & 60,507 PRs in 9,489 repositories; 30,718 eventually nudged & Created May 19 to December 6, 2025; censored December 7 \\
RQ2 displacement & 5,496 nudged developers with a clean first Teams nudge (recipient-addressed audit cohort) & 14 days before the tag and 14 days after the nudge; June to November 2025 \\
RQ3 labels & 30,718 nudged panel PRs; transport to 48,471 nudged training PRs & 100,049 supervised labels in the acceleration cohort \\
RQ4 learning & Acceleration and suppression training and validation cohorts, retrained per world & 85,041 and 133,619 training and validation labels; 8,643 and 20,509 removed per draw \\
RQ5 policy & The same retrained pipelines, each with its own threshold & 7,982 and 19,445 fixed SecurityUpdate test PRs, scored by both worlds \\
RQ6 operational impact & 15,700 Security PRs suppressed after launch (15,661 with shadow support) and 23,292 Security PRs accelerated in the discontinuity window, both projected from shadow-period PRs at the same acceleration scores; RD cohorts at each cutoff & Shadow period October 27 to December 7, 2025; suppressed PRs created before July 1, 2026 \\
Supporting & 10,948 acceleration-marked PRs in 517 repositories (Auto Merge) & Through September 4, 2026 \\
\bottomrule
\end{tabularx}
\end{table}
We fit a discrete-time complementary log-log hazard model with calendar-hour and PR-age-band effects. The model represents time since the most recent direct Teams, direct email, and escalation delivery using eight lag bins. Digest and recommender-assignment histories enter as controls, as do bot-rebase terms. The recommender's tag determines whom a direct Teams message reaches, but it is not itself the treatment; treatment begins when the message is delivered. Standard errors are clustered by repository. The unit of analysis is a PR-hour. Within an hour, multiple deliveries to multiple recipients of the same channel are collapsed to one intervention, so the estimand is the effect of a delivered intervention rather than an effect per recipient. When a delivery and an engagement occur in the same hour, their timestamps determine the ordering: if the engagement precedes the delivery, that hour remains untreated. This occurs in 310 of 6,577 such hours.

A qualifying engagement is a human approval, rejection, reset, comment, abandonment, completion, or non-bot commit; reactivation alone does not count. A PR remains at risk until its first qualifying engagement, bot closure, the 30-day cap, or the censor date. The causal interpretation additionally assumes that, within an hour, no unmeasured factor affects both whether a PR receives the intervention and whether the developer acts.

\subsection{RQ2: Effects on Other Developer Activity}
Each developer is anchored at their first Teams message linking a Dependabot PR in the feature store. Our primary cohort is the 5,496 developers whose first anchor is clean under the recipient-addressed definition: from 14 days before the recommender's tag through 14 days after the nudge, they received no other Teams nudge, card, or escalation addressed to them as message recipients. This criterion does not exclude a developer merely because they were the subject of an escalation sent to someone else. The pre-window ends at the tag, the tag-to-message interval is excluded, and the post window begins at the message. The post window also had to end before acceleration began acting. Email and digest messages may co-occur and are recorded rather than used as exclusion criteria.

We measure activity using Azure DevOps PR telemetry: comments, votes, completions, PR creations, and commits. For each developer, events are classified into four groups: the Dependabot PRs Nudger addressed to that developer; other Dependabot PRs; other generated PRs; and human-authored PRs, in the same or other repositories. Our headline measure, \textbf{non-Dependabot activity}, is the total of other generated and human-authored PR activity, excluding all Dependabot PRs, including those not targeted by Nudger. Thus the outcome is observable PR activity in Azure DevOps, not attention or productivity. Meetings, unrecorded coding, cognitive load, and time spent thinking are not observed.

Day 0 (the nudge day) is the first 24 hours after the message, not a calendar date. For each post-nudge day, expected activity is the clean-first population's pooled pre-window activity rate on the same weekday, multiplied by that day's observed exposure. Days outside a developer's extraction span are treated as missing rather than zero. As a second comparison, we observe not-yet-tagged developers over exactly the same clock interval; partially observed treated windows use the same observed subinterval on both sides. This is a contemporaneous comparison, not a calendar-date-only match. Both the nudge-day and 14-day within-population intervals use 5,000 paired developer-bootstrap replicates, retaining resampled developer multiplicities and re-estimating the pooled weekday baseline in each replicate.

\subsection{RQ3: Estimating Nudger's Contributions to Training Labels}
Attribution uses survival-weighted g-computation on the hazard panel with the production label definition. The factual predictor retains the delivered Teams, email, and escalation histories; the comparison sets those channel terms to zero while keeping the controls. We integrate the cumulative incidence in both arms only through each PR's observed follow-up, so later opportunities contribute according to the probability that the PR is still waiting for a decision. The no-Nudger arm therefore does not include labels that might have occurred during additional counterfactual follow-up. The contrast is consequently an estimate of incremental label generation over observed follow-up, not a full-lifetime counterfactual effect.

The factual and no-Nudger cumulative-incidence functionals give expected label counts of 11,910 and 3,893, respectively. Their difference, 8,017, is the estimated number of additional labels under the factual notification histories, split into merges and non-merge decisions. These values are not intended to reproduce the 17,840 raw observed labels one-for-one: the model assigns each PR a probability of having produced a label by its observed exit, so even a PR that actually produced a label contributes less than one in expectation.

Intervals come from 300 parametric draws of the fitted coefficients. Transport carries the per-nudged-PR rate to the acceleration training population, where 48,471 of 160,348 PRs were nudged (30.2\%). It assumes that the rate estimated on the 2025 panel holds for that population. We state this as an assumption and use it only to size the share of the training pool.

\subsection{RQ4 and RQ5: How Nudger Labels Change Models and Decisions}
RQ4 and RQ5 use the same retraining experiment. For each handler, we construct two versions of the training and validation data. The factual world is an experimental refit using the original labels, not the production deployed model. The no-Nudger world removes the estimated Nudger-attributable labels. Each world then trains its model and selects its own 80\%-precision operating threshold on its own SecurityUpdate validation rows. The resulting model and threshold are frozen before evaluation.

Both worlds are evaluated on exactly the same fixed set of factual test PRs. The test identities, labels, and observed outcomes are unchanged; the training and validation record and the repository-history features derived from each world's record differ. Thus the experiment asks how the downstream automation policy changes when the models are trained without the human decisions attributable to Nudger. It does not estimate what would have happened to the test PRs had Nudger never existed.

Both handlers use their existing chronological 70/15/15 split across all PR types. The acceleration cohort contains 100,049 supervised rows: 70,034 training, 15,007 validation, and a 7,982-PR SecurityUpdate test slice created July 18 to October 20, 2025. The suppression cohort contains 157,199 supervised rows: 110,039 training, 23,580 validation, and a 19,445-PR SecurityUpdate test slice created February 22 to April 3, 2026. Acceleration uses the existing four-family ensemble; suppression uses the existing LightGBM model. Component-family hyperparameters and random seeds are held fixed across worlds. Acceleration's global ensemble weights are selected separately in each world by the same validation search. Acceleration treats merge as the positive class, whereas suppression treats non-merge as the positive class.

In the no-Nudger world, each nudged training or validation PR with a supervised label has that label removed independently with an outcome-specific probability. For each outcome class, the removal probability is the RQ3 attributed label rate per nudged panel PR, multiplied by the handler's nudged population and divided by the number of nudged PRs in that class. This rescales the common RQ3 attributed label rates to the different outcome mixes of the two handler cohorts. The resulting probabilities are 0.6595 for merges and 0.2253 for non-merge decisions in the acceleration cohort, and 0.5740 and 0.2505 in the suppression cohort. A removed label is treated as unavailable for supervised fitting and is never rewritten as a negative.

Five repository outcome-history features are reconstructed for training, validation, and test PRs from each world's own record using production's stored denominators. Total closures remain unchanged because removing a label does not undo the underlying closure.

We run 12 label-removal draws with a fixed model seed and report the mean, standard deviation, and range across draws. This spread reflects variation across the removal draws rather than uncertainty about a population effect.

RQ4 evaluates the learned models. We report test AUC as a measure of ranking quality, the precision-constrained capability frontier, and the operating threshold selected on each world's validation data. The capability frontier is the largest share of the test population that can be selected at or above a given observed precision when the cutoff is chosen with hindsight on the test set; it is therefore descriptive, not a deployable threshold or a policy estimate.

RQ5 evaluates the resulting policies. For each world, the frozen model and its independently selected threshold are applied to the same fixed factual test PRs using that world's reconstructed history inputs. We compare the resulting decisions, the paired transitions between them, and the observed outcomes among the PRs selected by each policy. AUC and precision are secondary measures here.

\subsection{RQ6: Effects of Automated Policies in Production}
RQ6 measures human activity with an activity index: one unit per human vote and per terminal human act (abandonment or completion click), one for any non-Dependabot commit and one for any human comment; bot actions count zero. As in Section III.B, it observes recorded PR activity only. Acceleration and suppression each act at a per-type production cutoff; we evaluate both on Security PRs, which make up most of the PRs the handlers score and nearly all of those suppression closes. The handlers have different objectives, so we read acceleration by the merges it adds and suppression by the observable activity it avoids for the merges it forgoes. Both draw on the shadow period, the 41 days from October 27 to December 7, 2025 in which the acceleration model scored every PR and no handler acted on any score.

\textbf{Acceleration.} The production policy for Security PRs fast-tracks those whose merge-propensity score is at or above 0.553. Its primary estimate is a regression discontinuity at that cutoff on PRs created from December 11, 2025 until suppression launched: PRs just below and just above the cutoff are compared, the estimate is local to it, and the observed jump in treatment there expresses the result per accelerated PR. The shadow period serves twice, as a placebo for the same design at the same cutoff where nothing was treated, and as a supporting projection: each Security PR accelerated in the discontinuity window is given the shadow-period merge rate of its own score range, and the projected merges are compared with those observed. The projection assumes the score-to-outcome relationship held across the periods and has no confidence interval.

\textbf{Suppression.} The suppression model is a separate model that scores non-merge propensity; it launched in May 2026, and the production policy for Security PRs closes those scoring at or above 0.562. The primary estimate covers the whole suppressed population and is a shadow-period projection of the observable activity avoided and the merges forgone. The suppression model did not exist in the shadow period, so the projection indexes PRs by the acceleration score every shadow-period PR carries: each Security PR that suppression later closed is given the shadow-period merge rate and lifetime activity of its own score range, while who is suppressed is still decided by the suppression model alone. It rests on the same stability assumption, carries no confidence interval, and is not a causal estimate. A regression discontinuity at the 0.562 cutoff, estimated as for acceleration, adds complementary local evidence at the threshold, where the suppressed PRs are the most merge-likely.

\textbf{Auto Merge.} Auto Merge has no model score or cutoff, and we treat it as a supporting production consequence rather than an RQ6 estimate. Treatment is repository adoption, dated from the repository's first qualifying Auto Merge completion, and the outcome is the merge hazard of acceleration-marked PRs in adopting repositories, fit with repository fixed effects and a competing non-merge exit.

\section{Human responses to nudges (RQ1)}
The response is both immediate and large. In the hour a direct Teams message lands, the hazard of a first human action on the PR is 45.03 times the hazard of a not-yet-nudged PR in the same calendar hour (95\% CI [39.90, 50.82]). It falls to 12.98 [11.54, 14.60] over the next three hours, 3.31 [2.91, 3.76] at 4 to 12 hours and 1.90 [1.64, 2.20] at 13 to 24 hours (Fig. 2). A hazard ratio multiplies a rate, not a probability: the median nudged PR had already waited 506 hours, so the spike sits on a low baseline. Net of PR age and calendar hour, human action responds to the delivery, with most of the increase arriving within the hour.

\begin{figure}[t]
\centering
\includegraphics[width=\columnwidth]{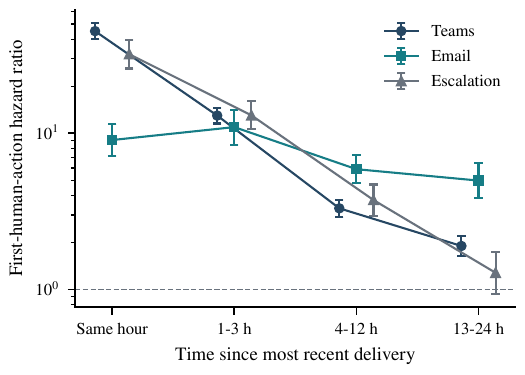}
\caption{Hazard of a first human action by time since the most recent delivery, relative to not-yet-nudged PRs in the same calendar hour, with repository-clustered 95\% intervals. Only the first 24 hours are shown; later bins condition on non-response.}
\label{fig:hazard}
\end{figure}
Channels differ in shape more than in direction. Email's same-hour ratio is 9.05 [7.16, 11.44], its 1-to-3-hour ratio 10.95 [8.45, 14.18], and it is still 4.98 [3.85, 6.43] at 13 to 24 hours. The digest leaves at one instant for every time zone, so its flatter profile is partly a dispatch schedule rather than evidence that email holds attention longer. Escalation's same-hour ratio is 32.06 [25.98, 39.57]; among the 23,465 PRs still ignored a day after a nudge, an escalation multiplies the hazard 38.43-fold [30.02, 49.19]. That is a response among non-responders, not a randomized comparison of channels.

The natural objection is that Nudger picks PRs that were about to get attention anyway. Our design addresses this selection concern by comparing a nudged PR with PRs of the same age that were open, unanswered, and not yet nudged in the same hour. The concentration of the effect in the delivery hour, rather than across the surrounding days, provides additional evidence against a purely anticipatory explanation. Engagement just before delivery is depressed because the queue targets PRs that are still open and unanswered; those lead coefficients reflect selection, and we read them neither as a pre-trend test nor as grounds to call the estimate conservative. Placebo and repository fixed-effect checks were limited to subsamples; they are diagnostics, not full-panel replications.

\section{Other PR activity after nudges (RQ2)}
Among the 5,496 developers in the recipient-addressed clean-first audit cohort, activity on the Dependabot PRs Nudger addressed to them rises to 0.3725 events per observed developer-day on the nudge day, from a pre-tag baseline near zero, then decays: 0.0540 over days 1 to 2, 0.0219 over days 3 to 6, 0.0099 over days 7 to 13 (Fig. 3A). Their non-Dependabot activity shows no detected shortfall on the nudge day. It is 0.994 of the weekday-matched expectation on the nudge day (95\% CI [0.950, 1.043]) and 0.995 over days 1 to 2. Over all 14 post days it is 0.9361, with a developer-bootstrap 95\% interval of [0.913, 0.960] (Fig. 3B). That interval excludes one, so the 14-day ratio is not a null result. The 14-day shortfall is descriptive and unattributed, not proof of causal displacement; our no-detected-shortfall claim concerns only the nudge day, where the induced activity is concentrated and the ratio is 0.994.

\begin{figure}[t]
\centering
\includegraphics[width=\columnwidth]{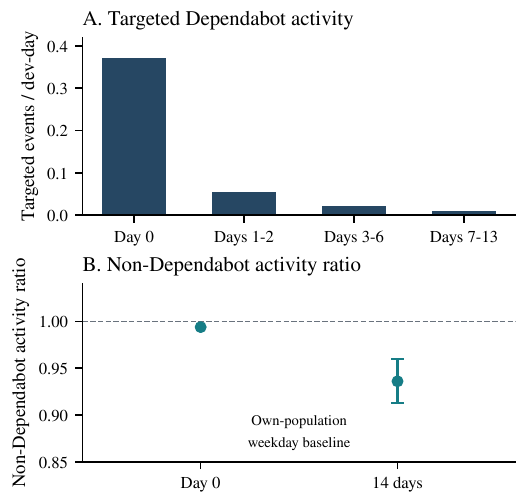}
\caption{Nudged activity and the displacement check for the 5,496-developer audit cohort. (A) Events on the Dependabot PRs Nudger addressed to the developer, per observed developer-day. (B) Non-Dependabot activity: the within-population weekday-matched ratio on the nudge day and over 14 days. The displayed interval belongs to the 14-day ratio only; both intervals are reported in the text.}
\label{fig:attention}
\end{figure}
The individual-level comparison is descriptive. Among the 4,783 with at least seven observed pre-days, 45.8\% acted on the targeted PR within two weeks, and the change in their non-Dependabot activity regressed on the change in targeted activity has slope +1.378; one-for-one substitution would give roughly minus one only under equal event costs and no correlated activity changes. Terciles of prior activity reproduce regression to the mean while the targeted response barely varies across them. Developers who ignored the nudge declined more than those who acted on it. These are self-selected comparisons and we read them as descriptive.

We detect no shortfall in other recorded PR activity on the nudge day: the ratio is 0.994. The positive individual-level slope is descriptive, not evidence against substitution. A smaller swap spread over two weeks is not excluded, since the targeted gain is about 1.2\% of non-Dependabot activity over 14 days, inside the interval's half-width. Neither result establishes unchanged effort or equality of activity; the supported claim is no detected same-day shortfall in observable PR activity.

\section{Estimated label contribution of nudging (RQ3)}
Under the production label definition, the factual versus no-Nudger contrast yields 8,017 expected incremental labels over the observed follow-up of the 30,718 nudged panel PRs, 95\% interval [5,566, 10,479]: 6,170 merge decisions [4,222, 8,466] and 1,847 HumanAbandoned or ManualFix decisions [1,350, 2,109], a merge share of 77.0\% [75.0\%, 80.8\%]. The factual and no-Nudger cumulative-incidence functionals are 11,910 and 3,893 labels, respectively (8,212 and 2,042 merges; 3,698 and 1,851 non-merge decisions), yielding the incremental difference of 8,017 and a factual-to-no-Nudger ratio of 3.06 under the observed-follow-up estimand (Section III.C). These are model-based counterfactual functionals, not a decomposition of the 17,840 raw observed labels among the same PRs, and the ratio is not a full-lifetime treatment multiplier. The volume is uncertain at roughly plus or minus 31\%; the mix is tight.

\begin{table}[t]
\caption{What the nudges added to the training record. Panel intervals are model-based; the transport row rests on the assumption stated in Section III.C.}
\label{tab:labels}
\centering
\small
\begin{tabularx}{\columnwidth}{@{}YYY@{}}
\toprule
\textbf{Quantity} & \textbf{Estimate} & \textbf{Denominator} \\
\midrule
Estimated additional production labels, factual versus no-Nudger intervention & 8,017 [5,566, 10,479] & 30,718 nudged panel PRs \\
Of which merges / non-merge decisions & 6,170 / 1,847 & Same total; merge share 77.0\% \\
Labels per nudged PR & 0.261 & Panel rate \\
Nudged PRs in the training population & 48,471 (30.2\% of 160,348) & Acceleration training data \\
Transported contribution & about 12,650, or 12.6\% & 100,049 supervised labels \\
\bottomrule
\end{tabularx}
\end{table}
Transporting the panel rate of 0.261 labels per nudged PR to the 48,471 nudged PRs in the acceleration training data gives about 12,650 labels, 12.6\% of the 100,049 supervised labels in that cohort (Table~\ref{tab:labels}). Under the fixed attribution procedure and the transport assumption, roughly one supervised label in eight in the acceleration training population is incremental to nudging in expectation. The figure is an expected count under the observed-follow-up estimand, not a roster of individually identified decisions, and its interval does not cover the transport.

A separate channel analysis uses the human-decision event definition, not the terminal production-label definition underlying the preceding attribution. In that analysis, a Teams message raises the hazard of a merge decision 50.59-fold and of a negative decision 20.44-fold in its hour, a ratio of 2.48; the email digest raises them 7.53- and 10.31-fold, a ratio of 0.73. The direct Teams association is relatively stronger for merge decisions, while the weekly digest is associated with relatively more non-merge decisions, the scarcer class. Because channels were not randomized, these differences indicate a composition risk to monitor, not an identified effect of changing the notification portfolio.

\section{Model performance after label removal (RQ4)}
Label removal affects 8,643 of 85,041 acceleration training and validation labels (10.2\%) and 20,509 of 133,619 for suppression (15.3\%). Most removed labels are merges because attribution found merges two to three times as often as non-merge decisions. In the SecurityUpdate validation rows used to calibrate each pipeline, the merge share falls from 50.6\% to 39.9\% for acceleration and the non-merge share rises from 39.5\% to 46.7\% for suppression, in all twelve draws.

Ranking quality changes modestly. Test AUC falls from 0.7509 to 0.7337 for acceleration (SD 0.0022 across draws) and from 0.8462 to 0.8426 for suppression (SD 0.0033). The no-Nudger and factual models thus have similar discrimination over the full test population.

Acceleration's high-precision coverage falls more substantially (Table~\ref{tab:frontier}). At 70\% and 75\% precision the two acceleration models are within a point of each other; at 80\%, the constraint the production policy targets, the no-Nudger models cover 7.01 points less of the test population, every draw below the factual value, and at 85\% the loss is 10.44 points. For suppression, the difference is small: 1.01 points at 80\%, about one replicate standard deviation, with two draws reversing its direction.

\begin{table}[t]
\caption{Largest share of the fixed test PRs each model can select at or above a precision constraint (columns), cutoff chosen with hindsight on the test set. No-Nudger rows are means of 12 models; differences are no-Nudger minus factual, in points. A capability measure, not a policy.}
\label{tab:frontier}
\centering
\small
\begin{tabularx}{\columnwidth}{@{}>{\raggedright\arraybackslash}p{6em}YYYY@{}}
\toprule
\textbf{Model} & \textbf{70\%} & \textbf{75\%} & \textbf{80\%} & \textbf{85\%} \\
\midrule
Acceleration, factual & 85.96\% & 72.28\% & 53.68\% & 34.20\% \\
Acceleration, no-Nudger & 86.40\% & 71.44\% & 46.67\% & 23.76\% \\
Difference & +0.44 & -0.84 & -7.01 & -10.44 \\
Suppression, factual & 35.61\% & 28.89\% & 23.10\% & 17.52\% \\
Suppression, no-Nudger & 35.80\% & 28.32\% & 22.09\% & 15.46\% \\
Difference & +0.19 & -0.56 & -1.01 & -2.06 \\
\bottomrule
\end{tabularx}
\end{table}
The operating thresholds move in opposite directions. The factual acceleration threshold is 0.68235; all twelve no-Nudger thresholds are stricter (0.7352 to 0.7773). The factual suppression threshold is 0.56431; all twelve no-Nudger thresholds are looser (0.5216 to 0.5614). The directions are consistent with the changed validation class mix under the 80\% precision rule, alongside retraining and score-scale changes: acceleration's validation pool became less positive and its cutoff stricter, while suppression's pool became more positive and its cutoff looser. This does not identify class mix as the sole mechanism; the retrained suppression model already exceeds 80\% precision at the factual cutoff on its reduced validation rows in every draw (81.3\% on average).

Label removal changes acceleration's high-precision capability and both pipelines' selected cutoffs, changes that a ranking metric does not show. RQ5 examines the resulting policy decisions.

\section{Policy selections after label removal (RQ5)}
A retrained model and its threshold are one policy; both experimental refits score the same fixed factual test PRs using their own reconstructed history inputs, and we compare their decisions PR by PR. The merge rates reported for selected PRs are the observed composition of the fixed test population: they describe which PRs a policy reached, not an effect of the policy on those PRs.

\subsection{Acceleration selects fewer PRs observed to merge}
Acceleration identifies PRs likely to merge and adds them to the Fast-Track path. The factual policy selects 2,025 of the 7,982 test PRs (25.37\%); the twelve no-Nudger policies select 492 on average (6.16\%). Coverage falls 19.21 percentage points (SD 2.37; range -22.66 to -13.62), in the same direction in every draw (Fig. 4). The selected sets merge at nearly the same rate, 86.57\% factual (1,753 merged) and 85.94\% no-Nudger (422.6 merged on average). The no-Nudger policy selects far fewer PRs without a substantial change in the observed merge rate among its selections.

\begin{figure}[t]
\centering
\includegraphics[width=\columnwidth]{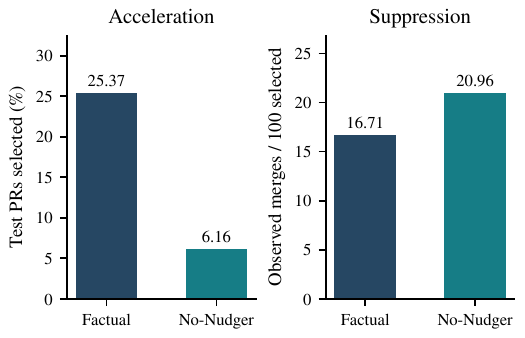}
\caption{Policy on the fixed factual test PRs, factual world against the mean of 12 no-Nudger retraining draws. Acceleration selects a quarter of the test PRs factually and a sixteenth without the attributed labels. Suppression selects more PRs, and the selected set contains more PRs that actually merged. Thresholds are chosen independently in each world; test identities and observed outcomes are identical, but history inputs are world-specific.}
\label{fig:policy}
\end{figure}
The paired decisions (Table~\ref{tab:transitions}) show almost no changes other than dropped factual selections: 0.25 PRs on average are selected only in the no-Nudger world, while 1,533.3 factual selections are dropped, and 1,331 of them (86.79\%) merged in the observed test record, essentially the factual selected set's own rate. The factual policy uses 47\% of the coverage its own frontier permits at 80\% precision; the no-Nudger policies use 13\% of theirs. Retraining on the reduced history lowers attainable coverage, and the selected thresholds use a smaller fraction of that coverage. Crossing the two worlds' models and thresholds on the same test PRs gives a descriptive decomposition of the 19.21-point reduction. At the factual threshold, the no-Nudger model reduces coverage by 8.48 points; with the factual model, the no-Nudger threshold reduces it by 11.84 points. Their joint reduction is 1.11 points smaller than the sum. This diagnostic does not identify separate causal effects.

\begin{table}[t]
\caption{Paired decisions on each handler's fixed factual test PRs. Means per removal draw; the same PRs appear in every draw.}
\label{tab:transitions}
\centering
\small
\begin{tabularx}{\columnwidth}{@{}YYY@{}}
\toprule
\textbf{Decision} & \textbf{Acceleration (7,982 PRs)} & \textbf{Suppression (19,445 PRs)} \\
\midrule
Selected in both worlds & 491.7 & 3,509.3 \\
Factual only & 1,533.3 & 176.8 \\
No-Nudger only & 0.25 & 1,017.8 \\
Neither & 5,956.8 & 14,741.3 \\
\bottomrule
\end{tabularx}
\end{table}
\subsection{Suppression selects more PRs observed to merge}
Suppression exists to close PRs that will not merge and spare reviewers the queue. The factual policy selects 3,686 of 19,445 test PRs (18.96\%); the no-Nudger policies select 4,527 on average (23.28\%). Of the factual selections, 616 merged in the observed record: 16.71 observed merges per 100 selected PRs, or 83.29\% precision for the non-merge target. Of the no-Nudger selections, 951 merged: 20.96 per 100, a rise of 4.25 (SD 1.37; range +2.68 to +6.53), positive in all twelve draws. Mean precision falls to 79.04\%, below the 80\% each world targeted on its own validation data in seven of twelve draws; in the same seven, the policy selects more PRs than its own 80\% frontier permits.

The selected set expands with some turnover (Table~\ref{tab:transitions}): 1,017.8 PRs are newly selected while 176.8 factual selections are dropped, and 38.84\% of the newly selected PRs nevertheless merged in the observed record, more than twice the factual policy's 16.71 per 100. On this unchanged test population, the suppression pipeline trained without the attributed decisions falls below the precision constraint it was calibrated to meet.

\subsection{Policy comparison and sensitivity checks}
Acceleration selects fewer PRs, while suppression selects more for closure. These changes are consistent with the altered validation class mix, alongside changes in learned scores and selected thresholds (Section VII), rather than an exclusively identified class-mix mechanism. The comparison is one retraining step, with no adaptation by developers, no re-targeting by Nudger and no second generation of models. A per-PR attribution sensitivity changes the acceleration coverage reduction and suppression selected-set merge-rate increase to -19.57 points and +4.52 per 100, consistent in direction.

\section{Production outcomes of automation (RQ6)}
RQ6 asks how acceleration and suppression change the tradeoff between observable human activity and PR outcomes, in the activity index of Section III.E. The two handlers have different objectives: acceleration is read by the merges it adds, suppression by the observable activity it avoids and the merges that costs. At acceleration's Security cutoff the regression discontinuity, its primary operational estimate, shows merges added without added recorded human work: 0.119 additional observed merges per accelerated PR (95\% CI [0.087, 0.150]), with a first stage of 0.9367. The lifetime activity index changes by -0.089 [-0.171, -0.006]; the fixed-14-day change of -0.062 [-0.140, 0.017] has an interval that includes zero. The contrast between these windows does not identify an activity-saving mechanism. Acceleration thus produces more observed merges while recorded human activity on the PR falls modestly. The shadow period agrees: the placebo at the same cutoff shows no discontinuity in merging or activity, and the projection for the 23,292 accelerated Security PRs gives 65.2 merges per 100 against 72.0 observed, 6.7 more per 100 accelerated PRs and 10.2 more in the score range just above the cutoff, supporting evidence rather than a causal estimate.

For suppression, the relevant operational tradeoff is the observable human activity avoided for the merges forgone. The shadow-period projection (Section III.E) covers 15,661 of 15,700 suppressed Security PRs and puts it, for the whole suppressed population, at 64.7 observable activity units avoided per 100 suppressed PRs at a cost of 14.4 merges forgone, or 4.50 activity units avoided per merge forgone. That is a whole-population projection resting on the stability of the score-to-outcome relationship across periods, not a causal estimate, and it carries no confidence interval.

The regression discontinuity at the suppression cutoff supplies complementary local evidence at the threshold: -0.314 merges [-0.353, -0.275] (-0.268 [-0.311, -0.224] within 14 days) and -0.993 activity units [-1.101, -0.884] per suppressed PR, 3.16 units per merge forgone. The exchange at the threshold is therefore less favorable than the projection's whole-population 4.50, because the PRs at the cutoff are the most merge-likely of those suppressed. A no-Nudger suppression policy, whose selected sets merge at 20.96 rather than 16.71 per 100 (Section VIII), would close more PRs that went on to merge.

Auto Merge is a supporting production consequence rather than part of RQ6: it acts downstream of acceleration and we measure it on merges only. Across 10,948 acceleration-marked PRs in 517 repositories that adopted Auto Merge, repository adoption is associated with a 2.32-fold higher merge hazard (95\% CI [1.95, 2.77]), corresponding to 16.3\% [12.1\%, 20.7\%] more model-standardized expected merges over the study period, or 127 [98, 157] additional merges per 1,000 PRs. The association is concentrated in a PR's first two days, when most Auto Merge sign-offs occur. Falsification checks support a conditional causal reading under the assumption stated in Section X.B. Same-repository PRs whose acceleration score never crossed the threshold, and which therefore could not be Auto Merged, show no increase (0.69 [0.50, 0.95] against 2.64 [2.08, 3.34] for marked PRs in an extended series); acceleration selection is unchanged at adoption; and 95.1\% of post-adoption bot completions carry the full Auto Merge signature.

\section{Discussion}
\subsection{Notification and downstream automation}
In this production system, human attention is both an operational resource and a source of training evidence. A nudge prompts a decision; that decision resolves a PR and enters the training record; the resulting record helps train the models; and the models and their thresholds determine which future PRs still require human attention. We measure this loop one link at a time rather than treating it as a single causal chain. The hazard result identifies the effect of a delivered nudge under the stated within-hour assumption. The displacement result is descriptive and limited to observable PR activity on the nudge day; the interpretation that Nudger mobilized attention that otherwise would have gone unused is consistent with the result but is not itself measured. The label count is an estimated counterfactual difference from the survival-weighted g-computation, under the stated transport assumption. The retraining experiment then compares factual and no-Nudger pipelines on the same fixed test population, first as learned models and then as automation policies. These results show how notification can change the training data and subsequent automation policies.

Changes in model ranking and policy selection require separate evaluation, as in RQ4 and RQ5: AUC moved by 0.017 and 0.004, while policy coverage moved by 19 percentage points for acceleration and 4.3 points for suppression, because models and validation-selected thresholds can both change with the training and validation record. AUC alone does not capture these changes in automation decisions.

\subsection{Threats to validity}
RQ1. Nudges were not randomized. The hazard compares nudged and not-yet-nudged PR-hours within calendar hours under age adjustment, conditional on PRs that were eventually nudged, with bot closure treated as non-informative censoring. The same-hour ordering rule biases that bin toward the null.

RQ2. The baseline is a pooled weekday rate, not each developer's own. The recipient-addressed clean-first criterion excludes about a third of candidate first anchors. 353 developers contribute post days only; the tag-to-nudge interval is excluded, so displacement triggered by the recommender's assignment itself is unmeasured. The 14-day ratio sits below one, but the observed shortfall remains unattributed and does not by itself establish displacement. The no-detected-shortfall finding is not an equivalence test, and Azure DevOps events are not effort.

RQ3. Our uncertainty interval for the 8,017 label estimate comes from parametric uncertainty in the fitted hazard model rather than a separate repository-level bootstrap. The analysis estimates how many additional labels Nudger generates in aggregate, but cannot identify exactly which individual labels are caused by Nudger. Extending that estimated rate to the larger training population assumes the observed rate is transportable.

RQ4. AUC and the frontier are computed on one fixed test slice per handler. The persisted artifacts do not separate changes in outcome prevalence from changes in score scale when explaining the selected thresholds.

RQ5. Results condition on the removal scheme, the five reconstructed features, fixed component-family hyperparameters and each world's validation pool. The suppression cohort is later than the acceleration cohort and overlaps acceleration's active period, so the two handlers' magnitudes are not a controlled comparison of learners.

RQ6, supporting results and transfer. The shadow projections assume the score-to-outcome relationship held from the shadow period into the later periods; within fixed score ranges the merge rate differed between the periods, the shadow period holds few PRs above the acceleration cutoff, and the projections carry no interval.

Discontinuity estimates are local linear fits with data-driven bandwidths and repository-clustered errors, scaled by the observed treatment jump and local to their cutoffs. Their intervals treat that estimated jump as fixed and use the larger of 1.96 and the empirical placebo critical value; only the suppression outcomes required the larger value. Auto Merge adoption is first observed use, not verified capability onset, and the model-standardized expected-merge contrast has a causal reading only if no unmeasured change specific to marked PRs coincides with first use. All results come from one company, one bot and one code-review platform with auto-complete armed by default; the loop should transfer, the effect sizes may not.

\subsection{Implications for practice}
Notification has a second output beyond the immediate response: it changes the supply of training labels. In our data, Nudger-attributable decisions account for roughly one supervised label in eight, and removing those labels shifts the acceleration policy from selecting about one quarter of the test PRs to about one sixteenth. This suggests that notification systems can affect downstream automation through the training evidence they generate, not only through the immediate human response.

For systems in which these labels feed later automation, retaining notification timestamps, targets, PR identifiers, and decision provenance makes that pathway auditable. The separate human-decision analysis in Section VI associates channels with different outcome mixes. These observational differences motivate monitoring class composition, not a causal claim about how changing the notification portfolio would affect downstream learning.

Finally, missing decisions reduce supervision and change the repository-history evidence available to the models; they are not automatically negative labels. Interventions to obtain human decisions can change the evidence available to learned maintenance policies. In this system, the notification and modeling components are consequently part of the same feedback process.

\section{Related work}
Empirical studies of dependency updates document delayed upgrades, the role of automated update PRs in encouraging them, and the mixed fate of security updates \cite{kula2018dependencies,mirhosseini2017automated,alfadel2021dependabot,mohayeji2023resolution,rebatchi2024dependabot}. Production tooling for those PRs is, as publicly documented, rule-based or crowd-derived: Scala Steward opens update PRs \cite{scalasteward2026}; repositories automate approval and merging of Dependabot PRs with rules \cite{github2026actions}; and the attached decision signals aggregate other users' experience: Dependabot's compatibility score is the share of passing CI runs for the same update in other public repositories \cite{github2026compat,rombaut2024crowd}, and Renovate's Merge Confidence combines package age, adoption and test passing behind a private algorithm and can gate automerge on paid plans \cite{renovate2026mergeconfidence}. So far as their public documentation shows, none trains on the deploying organization's own review decisions or closes PRs with a learned model.

Learned prediction of PR outcomes predates the bots \cite{gousios2014exploratory,maddila2019predicting,vanderveen2015prioritizing}. Learned gating of code changes is in production at Meta: diff risk scores trained on past incidents gate the riskiest diffs \cite{abreu2025moving}, and RADAR chains eligibility gates, a learned risk score, LLM-based review and deterministic validation to land diffs, including AI-generated ones \cite{adams2026radar}. RADAR is the closest learned-gating precedent we found; it scores arbitrary changes for incident risk and routes risky ones to humans, whereas our handlers score dependency-update PRs for merge and non-merge propensity, learn from the organization's own review decisions, and include a learned closure path. Neither Meta system studies the supply of its own training labels.

Nudge is the closest deployed predecessor to our notification handler: it estimates PR lifetime, detects inactivity and notifies the right actor, evaluated with pull-request-level randomization \cite{maddila2023nudge}; Meta's NudgeBot ranks whom to nudge by the probability of acting, evaluated in a cluster-randomized experiment \cite{shan2022nudges}. Our setting lacks randomization, hence the hazard design on each PR's own risk history, and our question extends past the notified PR to the models trained on its outcome. Reviewer recommendation supplies the routing step: WhoDo's production evaluation discusses limitations of retrospective evaluation \cite{asthana2019whodo}, while Rigby et al. measure accuracy, latency and workload moving differently online than in backtests \cite{rigby2026reviewer}; review latency has technical and social determinants \cite{yu2015wait}. Bots can be classified by interaction and initiative \cite{lebeuf2019bots}, and developers report distracting bot noise \cite{wessel2021dont}; our displacement check is a narrow, telemetry-bounded answer to one form of that concern.

Production machine-learning studies describe how data pipelines and operating processes shape model behavior \cite{amershi2019mlse}; hidden feedback loops are a named hazard of deployed ML systems \cite{sculley2015hidden}; selective-label analyses show how decision processes determine which outcomes become observable \cite{lakkaraju2017selective}; and performative prediction formalizes the case in which acting on a prediction shifts the distribution the model is retrained on \cite{perdomo2020performative}. Selective prediction uses a threshold to control the risk-coverage tradeoff of a fixed learned model \cite{geifman2017selective}; temperature scaling calibrates confidence while preserving predicted classes and accuracy \cite{guo2017calibration}. The closest software-engineering precedents are Facebook's predictive test selection, which schedules full learning test runs on about a quarter of changes so its training data keep recording outcomes the deployed selection would skip \cite{machalica2019predictive}, and Wessel et al.'s finding that a code-review bot's adoption raises merged and lowers non-merged PR counts \cite{wessel2022quality}, a shift in the outcome distribution a downstream model would learn from.

We found no prior empirical account in software engineering that follows this sequence from notification to human decision, training label, retrained model and downstream policy.

\section{Conclusion}
A human decision prompted by a nudge both resolves a PR and supplies training evidence. In Microsoft's Dependabot deployment, a Teams nudge multiplies the hazard of a first human action 45-fold in the hour it arrives; in the separate developer-level audit, no same-day shortfall in other recorded PR activity is detected. Trained without the estimated Nudger-attributable supervision and with reconstructed history evidence, the models rank almost as well but behave differently as policies: acceleration covers a sixteenth of the test PRs instead of a quarter, while suppression newly selects about 1,018 PRs the factual policy leaves alone, 38.8\% of which merged in the observed test record. For suppression, forgone merges are the measurable cost of avoided human PR activity. Interventions to obtain human decisions can change the evidence available to learned maintenance policies; missing decisions are not automatically negative labels.

\section*{Acknowledgments}
Microsoft 365 Copilot assisted in drafting and revising the manuscript text throughout and in the analysis and supporting code. The authors reviewed and revised all content and take full responsibility for it.

\label{end:main}
\clearpage
\bibliographystyle{IEEEtran}
\bibliography{references}

@inproceedings{alfadel2021dependabot,
  author    = {Mahmoud Alfadel and Diego Elias Costa and Emad Shihab and Mouafak Mkhallalati},
  title     = {On the Use of {Dependabot} Security Pull Requests},
  booktitle = {Proceedings of the 18th IEEE/ACM International Conference on Mining Software Repositories},
  pages     = {254--265},
  year      = {2021},
  doi       = {10.1109/MSR52588.2021.00037}
}

@article{kula2018dependencies,
  author  = {Raula Gaikovina Kula and Daniel M. German and Ali Ouni and Takashi Ishio and Katsuro Inoue},
  title   = {Do Developers Update Their Library Dependencies? An Empirical Study on the Impact of Security Advisories on Library Migration},
  journal = {Empirical Software Engineering},
  volume  = {23},
  number  = {1},
  pages   = {384--417},
  year    = {2018},
  doi     = {10.1007/s10664-017-9521-5}
}

@inproceedings{mirhosseini2017automated,
  author    = {Samim Mirhosseini and Chris Parnin},
  title     = {Can Automated Pull Requests Encourage Software Developers to Upgrade Out-of-Date Dependencies?},
  booktitle = {Proceedings of the 32nd IEEE/ACM International Conference on Automated Software Engineering},
  pages     = {84--94},
  year      = {2017},
  doi       = {10.1109/ASE.2017.8115621}
}

@inproceedings{mohayeji2023resolution,
  author    = {Hamid Mohayeji and Andrei Agaronian and Eleni Constantinou and Nicola Zannone and Alexander Serebrenik},
  title     = {Investigating the Resolution of Vulnerable Dependencies with {Dependabot} Security Updates},
  booktitle = {Proceedings of the 20th IEEE/ACM International Conference on Mining Software Repositories},
  pages     = {234--246},
  year      = {2023},
  doi       = {10.1109/MSR59073.2023.00042}
}

@article{rebatchi2024dependabot,
  author  = {Hocine Rebatchi and T{\'e}gawend{\'e} F. Bissyand{\'e} and Naouel Moha},
  title   = {{Dependabot} and Security Pull Requests: Large Empirical Study},
  journal = {Empirical Software Engineering},
  volume  = {29},
  number  = {5},
  pages   = {128},
  year    = {2024},
  doi     = {10.1007/s10664-024-10523-y}
}

@misc{scalasteward2026,
  author       = {{Scala Steward contributors}},
  title        = {{Scala Steward}: A bot that helps you keep your projects up-to-date},
  howpublished = {GitHub repository, \url{https://github.com/scala-steward-org/scala-steward}},
  year         = {2026},
  note         = {Accessed September 2026}
}

@misc{github2026actions,
  author       = {{GitHub}},
  title        = {Automating {Dependabot} with {GitHub} {Actions}},
  howpublished = {GitHub Docs, \url{https://docs.github.com/en/code-security/tutorials/secure-your-dependencies/automate-dependabot-with-actions}},
  year         = {2026},
  note         = {Accessed September 2026}
}

@misc{github2026compat,
  author       = {{GitHub}},
  title        = {{Dependabot} security updates},
  howpublished = {GitHub Docs, \url{https://docs.github.com/en/code-security/concepts/supply-chain-security/dependabot-security-updates}},
  year         = {2026},
  note         = {Accessed September 2026}
}

@misc{rombaut2024crowd,
  author       = {Benjamin Rombaut and Filipe R. Cogo and Ahmed E. Hassan},
  title        = {Leveraging the Crowd for Dependency Management: An Empirical Study on the {Dependabot} Compatibility Score},
  howpublished = {arXiv:2403.09012},
  year         = {2024},
  doi          = {10.48550/arXiv.2403.09012}
}

@misc{renovate2026mergeconfidence,
  author       = {{Mend}},
  title        = {Merge Confidence},
  howpublished = {Renovate Docs, \url{https://docs.renovatebot.com/merge-confidence/}},
  year         = {2026},
  note         = {Accessed September 2026}
}

@inproceedings{gousios2014exploratory,
  author    = {Georgios Gousios and Martin Pinzger and Arie van Deursen},
  title     = {An Exploratory Study of the Pull-based Software Development Model},
  booktitle = {Proceedings of the 36th International Conference on Software Engineering},
  pages     = {345--355},
  year      = {2014},
  doi       = {10.1145/2568225.2568260}
}

@inproceedings{maddila2019predicting,
  author    = {Chandra Maddila and Chetan Bansal and Nachiappan Nagappan},
  title     = {Predicting Pull Request Completion Time: A Case Study on Large Scale Cloud Services},
  booktitle = {Proceedings of the 27th ACM Joint European Software Engineering Conference and Symposium on the Foundations of Software Engineering},
  pages     = {874--882},
  year      = {2019},
  doi       = {10.1145/3338906.3340457}
}

@inproceedings{vanderveen2015prioritizing,
  author    = {Erik van der Veen and Georgios Gousios and Andy Zaidman},
  title     = {Automatically Prioritizing Pull Requests},
  booktitle = {Proceedings of the 12th IEEE/ACM Working Conference on Mining Software Repositories},
  pages     = {357--361},
  year      = {2015},
  doi       = {10.1109/MSR.2015.40}
}

@inproceedings{abreu2025moving,
  author    = {Rui Abreu and Vijayaraghavan Murali and Peter C. Rigby and Chandra Maddila and Weiyan Sun and Jun Ge and Kaavya Chinniah and Audris Mockus and Megh Mehta and Nachiappan Nagappan},
  title     = {Moving Faster and Reducing Risk: Using {LLMs} in Release Deployment},
  booktitle = {Proceedings of the 47th IEEE/ACM International Conference on Software Engineering: Software Engineering in Practice},
  pages     = {448--457},
  year      = {2025},
  doi       = {10.1109/ICSE-SEIP66354.2025.00045}
}

@misc{adams2026radar,
  author        = {Chris Adams and Arjun Singh Banga and Parveen Bansal and Souvik Bhattacharya and Payal Bhuptani and Rujin Cao and Pedro Canahuati and Nate Cook and Brian Ellis and Prabhakar Goyal and Gurinder Grewal and Tianyu He and Matt Labunka and Alex Manners and David Molnar and Ging Cee Ng and Vishal Parekh and Jiefu Pei and Frederic Sagnes and James Saindon and Will Shackleton and Sid Sidhu and Gursharan Singh and Karthik Chengayan Sridhar and Matt Steiner and Pratibha Udmalpet and Sean Xia and Stacey Yan and Audris Mockus and Peter Rigby and Nachiappan Nagappan},
  title         = {Automating Low-Risk Code Review at {Meta}: {RADAR}, Risk Calibration, and Review Efficiency},
  howpublished  = {arXiv:2605.30208},
  year          = {2026},
  doi           = {10.48550/arXiv.2605.30208}
}

@article{maddila2023nudge,
  author  = {Chandra Maddila and Sai Surya Upadrasta and Chetan Bansal and Nachiappan Nagappan and Georgios Gousios and Arie van Deursen},
  title   = {Nudge: Accelerating Overdue Pull Requests toward Completion},
  journal = {ACM Transactions on Software Engineering and Methodology},
  volume  = {32},
  number  = {2},
  pages   = {35:1--35:30},
  year    = {2023},
  doi     = {10.1145/3544791}
}

@inproceedings{shan2022nudges,
  author    = {Qianhua Shan and David Sukhdeo and Qianying Huang and Seth Rogers and Lawrence Chen and Elise Paradis and Peter C. Rigby and Nachiappan Nagappan},
  title     = {Using Nudges to Accelerate Code Reviews at Scale},
  booktitle = {Proceedings of the 30th ACM Joint European Software Engineering Conference and Symposium on the Foundations of Software Engineering},
  pages     = {472--482},
  year      = {2022},
  doi       = {10.1145/3540250.3549104}
}

@inproceedings{asthana2019whodo,
  author    = {Sumit Asthana and Rahul Kumar and Ranjita Bhagwan and Christian Bird and Chetan Bansal and Chandra Maddila and Sonu Mehta and B. Ashok},
  title     = {{WhoDo}: Automating Reviewer Suggestions at Scale},
  booktitle = {Proceedings of the 27th ACM Joint European Software Engineering Conference and Symposium on the Foundations of Software Engineering},
  pages     = {937--945},
  year      = {2019},
  doi       = {10.1145/3338906.3340449}
}

@article{rigby2026reviewer,
  author  = {Peter C. Rigby and Seth Rogers and Sadruddin Saleem and Parth Suresh and Daniel Suskin and Patrick Riggs and Chandra Maddila and Nachiappan Nagappan and Audris Mockus},
  title   = {Improving Code Reviewer Recommendation: Accuracy, Latency, Workload, and Bystanders},
  journal = {ACM Transactions on Software Engineering and Methodology},
  volume  = {35},
  number  = {1},
  pages   = {24:1--24:23},
  year    = {2026},
  doi     = {10.1145/3736405}
}

@inproceedings{yu2015wait,
  author    = {Yue Yu and Huaimin Wang and Vladimir Filkov and Premkumar Devanbu and Bogdan Vasilescu},
  title     = {Wait for It: Determinants of Pull Request Evaluation Latency on {GitHub}},
  booktitle = {Proceedings of the 12th IEEE/ACM Working Conference on Mining Software Repositories},
  pages     = {367--371},
  year      = {2015},
  doi       = {10.1109/MSR.2015.42}
}

@inproceedings{lebeuf2019bots,
  author    = {Carlene Lebeuf and Alexey Zagalsky and Matthieu Foucault and Margaret-Anne Storey},
  title     = {Defining and Classifying Software Bots: A Faceted Taxonomy},
  booktitle = {Proceedings of the 1st IEEE/ACM International Workshop on Bots in Software Engineering},
  pages     = {1--6},
  year      = {2019},
  doi       = {10.1109/BotSE.2019.00008}
}

@article{wessel2021dont,
  author  = {Mairieli Santos Wessel and Igor Wiese and Igor Steinmacher and Marco Aur{\'e}lio Gerosa},
  title   = {Don't Disturb Me: Challenges of Interacting with Software Bots on Open Source Software Projects},
  journal = {Proceedings of the ACM on Human-Computer Interaction},
  volume  = {5},
  number  = {CSCW2},
  pages   = {301:1--301:21},
  year    = {2021},
  doi     = {10.1145/3476042}
}

@inproceedings{amershi2019mlse,
  author    = {Saleema Amershi and Andrew Begel and Christian Bird and Robert DeLine and Harald Gall and Ece Kamar and Nachiappan Nagappan and Besmira Nushi and Thomas Zimmermann},
  title     = {Software Engineering for Machine Learning: A Case Study},
  booktitle = {Proceedings of the 41st International Conference on Software Engineering: Software Engineering in Practice},
  pages     = {291--300},
  year      = {2019},
  doi       = {10.1109/ICSE-SEIP.2019.00042}
}

@inproceedings{sculley2015hidden,
  author    = {D. Sculley and Gary Holt and Daniel Golovin and Eugene Davydov and Todd Phillips and Dietmar Ebner and Vinay Chaudhary and Michael Young and Jean-Fran{\c{c}}ois Crespo and Dan Dennison},
  title     = {Hidden Technical Debt in Machine Learning Systems},
  booktitle = {Advances in Neural Information Processing Systems},
  volume    = {28},
  pages     = {2503--2511},
  year      = {2015}
}

@inproceedings{lakkaraju2017selective,
  title     = {The Selective Labels Problem: Evaluating Algorithmic Predictions in the Presence of Unobservables},
  author    = {Lakkaraju, Himabindu and Kleinberg, Jon and Leskovec, Jure and Ludwig, Jens and Mullainathan, Sendhil},
  booktitle = {Proceedings of the 23rd ACM SIGKDD International Conference on Knowledge Discovery and Data Mining},
  pages     = {275--284},
  year      = {2017},
  doi       = {10.1145/3097983.3098066}
}

@inproceedings{perdomo2020performative,
  author    = {Juan C. Perdomo and Tijana Zrnic and Celestine Mendler-D{\"u}nner and Moritz Hardt},
  title     = {Performative Prediction},
  booktitle = {Proceedings of the 37th International Conference on Machine Learning},
  series    = {Proceedings of Machine Learning Research},
  volume    = {119},
  pages     = {7599--7609},
  year      = {2020}
}

@inproceedings{geifman2017selective,
  author    = {Yonatan Geifman and Ran El-Yaniv},
  title     = {Selective Classification for Deep Neural Networks},
  booktitle = {Advances in Neural Information Processing Systems},
  volume    = {30},
  pages     = {4878--4887},
  year      = {2017}
}

@inproceedings{guo2017calibration,
  author    = {Chuan Guo and Geoff Pleiss and Yu Sun and Kilian Q. Weinberger},
  title     = {On Calibration of Modern Neural Networks},
  booktitle = {Proceedings of the 34th International Conference on Machine Learning},
  pages     = {1321--1330},
  year      = {2017}
}

@inproceedings{machalica2019predictive,
  author    = {Mateusz Machalica and Alex Samylkin and Meredith Porth and Satish Chandra},
  title     = {Predictive Test Selection},
  booktitle = {Proceedings of the 41st International Conference on Software Engineering: Software Engineering in Practice},
  pages     = {91--100},
  year      = {2019},
  doi       = {10.1109/ICSE-SEIP.2019.00018}
}

@article{wessel2022quality,
  author  = {Mairieli Wessel and Alexander Serebrenik and Igor Wiese and Igor Steinmacher and Marco A. Gerosa},
  title   = {Quality Gatekeepers: Investigating the Effects of Code Review Bots on Pull Request Activities},
  journal = {Empirical Software Engineering},
  volume  = {27},
  number  = {5},
  pages   = {108},
  year    = {2022},
  doi     = {10.1007/s10664-022-10130-9}
}
\end{document}